\documentclass[reqno,a4paper,11pt]{article}
\usepackage{amssymb,amsmath,amsthm}
\usepackage{tikz, cite}
\usepackage{url}
\usepackage{color}
\usepackage{cancel} 
\usepackage{vmargin}
\usepackage{todonotes} 
\usepackage[toc]{appendix}
\usepackage[skip=0.2cm]{parskip}
\usepackage{setspace}
\def\m@th{\mathsurround=0pt}
\mathchardef\bracell="0365
\def\upbrall{$\m@th\bracell$}
\def\undertilde#1{\mathop{\vtop{\ialign{##\crcr
    $\hfil\displaystyle{#1}\hfil$\crcr
     \noalign
     {\kern1.5pt\nointerlineskip}
     \upbrall\crcr\noalign{\kern1pt
   }}}}\limits}
\mathchardef\hatcell="0362
\def\dobrall{$\m@th\hatcell$}
\def\underhat#1{\mathop{\vtop{\ialign{##\crcr
    $\hfil\displaystyle{#1}\hfil$\crcr
     \noalign
     {\kern1.5pt\nointerlineskip}
     \dobrall\crcr\noalign{\kern1pt
   }}}}\limits}
\usetikzlibrary{arrows,automata}
\usetikzlibrary{positioning}

\newcommand{\gm}{\gamma}

\newcommand{\dd}{\delta}
\newcommand{\sg}{\sigma}
\newcommand{\kp}{\kappa}

\newcommand{\be}{\begin{equation}}
\newcommand{\ee}{\end{equation}}
\newcommand{\bea}{\begin{eqnarray}}
\newcommand{\eea}{\end{eqnarray}}
\newcommand{\bse}{\begin{subequations}}
\newcommand{\ese}{\end{subequations}}

\newcommand{\vf}{\varphi}

\newcommand{\wh}{\widehat}
\newcommand{\ol}{\overline}
\newcommand{\wt}{\widetilde}

\newcommand{\bI}{{\bf I}}

\newcommand{\bU}{{\bf U}}

\newcommand{\bun}{\boldsymbol{1}}

 \newcommand{\pl}{\partial}

\newcommand{\mbe}{{\boldsymbol e}}

\newcommand{\bG}{{\boldsymbol G}}
\newcommand{\bV}{{\boldsymbol V}}

\newcommand{\bv}{{\boldsymbol v}}

\newcommand{\bS}{{\boldsymbol S}}

\newcommand{\bT}{{\boldsymbol T}}
\newcommand{\bM}{{\boldsymbol M}}
\newcommand{\bN}{{\boldsymbol N}}
\newcommand{\bD}{{\boldsymbol D}}

\newcommand{\bJ}{{\boldsymbol J}}

\newcommand{\bw}{{\boldsymbol w}}

\newcommand{\bW}{{\boldsymbol W}}

\newtheorem{definition}{Definition}[section]

\newtheorem{theorem}[definition]{Theorem}

\newtheorem{lemma}[definition]{Lemma} 
\numberwithin{equation}{section}
\newtheorem{rmk}[definition]{Remark}

\title{Lagrangian multiforms for the Landau--Lifschitz \\ and Krichever--Novikov hierarchies}
\author{Frank Nijhoff\,, ~~~Cheng Zhang\,, ~~~ Da-jun Zhang
}
\date{\empty}

\begin{document}
\maketitle

\abstract{We construct a coupled system of PDEs for spin vectors that generates the 
entire hierarchy of Landau--Lifschitz (LL) equations in terms of Miwa variables  
labelled by uniformising parameters of an elliptic curve. The system is multidimensionally consistent, 
and possesses a Lagrangian multiform, {\it i.e.}, a $2$-form valued Lagrangian on the space of 
(possibly infinitely many) Miwa variables. 
The multiform Euler--Lagrange equations arising from a double-zero structure of the 
exterior derivative of the Lagrangian $2$-form are a manifestation of the multidimensional 
consistency of the model. An analogous Lagrangian $2$-form is constructed for the Krichever--Novikov 
(KN) hierarchy, which arises as the spin-zero case of the LL system with general spin length.  
}

\section{Introduction}
The Landau--Lifschitz (LL) equation \cite{LL},
\begin{equation}\label{eq:LL}
\pl_t\bS=\bS\times\pl_x^2\bS+\bS\times\bJ\bS\ ,
\end{equation}
describes the dynamics of a three-component spin (or magnetization) vector $ \bS=(S_1,S_2,S_3) \in \mathbb R^3$ of unit length:
$\bS^2=\bS\cdot\bS=1$, in an anisotropic medium described by a constant diagonal
matrix $\bJ={\rm diag}(J_1,J_2,J_3)$.
Its integrability is of \emph{elliptic} type, see \cite{FT}:
the zero-curvature (Lax) representation of Sklyanin \cite{Skly79} carries a spectral
parameter on an elliptic curve, and the anisotropies $J_i$ are elliptic functions
evaluated at a fixed point of that curve. According to the degeneracy of $\bJ$ the
model specialises to the isotropic Heisenberg ferromagnet ($J_1=J_2=J_3$, XXX), to the
uniaxially anisotropic model ($J_1=J_2\neq J_3$, XXZ), or to the fully anisotropic
model (XYZ), whose quantum counterpart is Baxter's eight-vertex model \cite{Baxter}.

In the isotropic and uniaxial cases both the classical and the quantum theory are
well developed. In the fully anisotropic case the results are far sparser: besides
the Lax pair \cite{Skly79}, one has multi-soliton solutions \cite{Date}, finite-gap
solutions in terms of Prym theta functions \cite{Belokolos} and an inverse scattering
scheme based on a Riemann--Hilbert problem on the torus \cite{Mikhailov,Rodin, Rodin1}. Also a recursion 
operator was found for the LL hierarchy~\cite{Barouch} and a semi-discrete version was given in \cite{Skly1982}. 
The first fully discrete analogue of the LL model was constructed in \cite{NijPap}, while 
some subsequent presentations of discrete analogues were given in \cite{AdYv} and \cite{Adler2000}.  
In the quantum case, the quantum version, {\it i.e.}, the XYZ model,  was treated in \cite{TakhFadd, Skly1982, Skly1983} by the means of Bethe Ansatz (or quantum inverse scattering) approach, but this approach is hampered by the absence of a proper vacuum state. So far very few results 
exist on the correlation functions associated with that model, where in the uniaxial and isotropic 
cases a lot of progress has been made in the last few decades.

In the present paper, we establish the {\em Lagrangian multiform} structures for the {\em generating PDEs} of the LL hierarchy.  The Lagrangian multiform structures for the generating PDEs of the Krichever--Novikov (KN) hierarchy, as  the ``spin-zero" counterpart of the LL hierarchy,  are also developed.

The notion of generating PDEs was first introduced in \cite{NHJ} in the context of Korteweg--de Vries (KdV) hierarchy as a system of PDEs encoding the entire KdV hierarchy in one stroke: the KdV and higher-order KdV equations in the hierarchy can be ``un-peeled" through a systematic expansion of the independent (Miwa) variables \cite{NHJ} (see also \cite{TN1,NijPengZhang} for Boussinesq-type generating PDEs). 
Here, we present the generating PDEs for the LL hierarchy as an elliptic ``two-spin" system in terms of Miwa variables labelled by
uniformising parameters of an elliptic curve, and give a direct proof of their multidimensional consistency, which allows for consistently adding an arbitrary number of independent variables\footnote{In a restricted sense this model was already known to Cherednik, \cite{Cher81}, as an anisotropic chiral type model. However, a precise notion of multidimensional consistency (MDC) was lacking at that time, and the concept of Lagrangian multiforms did not yet exist. Although he presented a chiral type Lagrangian, the lack of detail makes it difficult to assert a direct connection with the Lagrangians presented here.}. 
A systematic expansion of the generating system as its parameters coalesce recovers the LL equation and its higher-order commuting flows, together with their Lax representations. The  generating PDEs of the KN hierarchy are also constructed as the ``spin-zero" counterpart. 

The Lagrangian multiform theory was initiated as a variational framework for multi-dimensionally consistent systems \cite{LobbNij} (see \cite{BS, NW, Nij} for the notion of multidimensional consistency, and see \cite{Lobb-Nijhoff-2018, Boll-Petrera-Suris} for the variational aspects). In this framework, a Lagrangian multiform is understood as a geometric object, in the present case a $2$-form 
\[ \mathsf{L}= \sum_{\nu,\mu} \mathcal{L}_{\nu,\mu}{\rm d}X_{\alpha_\nu}\wedge{\rm d}X_{\alpha_\mu}\ ,  \] 
in terms of Miwa variables $X_\alpha$ (labelled by a continuous parameter $\alpha$, and where the 
summation labels $\mu,\nu$ run over an arbitrary index set) and with Lagrangian components 
$\mathcal{L}_{\nu,\mu}$, whose action functional 
\[ \mathcal{S}[\bU(\{X_{\alpha_\nu} \});\mathcal{W}]=\int_\mathcal{W} \mathsf{L}\ ,   \]
is a functional of both the field variables, encoded in the vector $\bU$ which is a function of 
the Miwa variables, and of arbitrary (smooth) $2$-dimensional submanifolds $\mathcal{W}$ in the 
ambient infinite-dimensional space of Miwa variables.  The multiform variational principle requires stationarity under variation not only with respect to dependent variables $\bU$ (corresponding to the usual Euler--Lagrange (EL) equations on any submanifold $\mathcal{W}$), but also  with respect to local deformations of the submanifolds $\mathcal{W}$. These requirements can be succinctly encoded by the condition $\delta{\rm d}\mathsf{L}=0$, where $\delta$ denotes an arbitrary local variation of the fields $\bU$. 
This approach has subsequently been developed for hierarchies of integrable PDEs,  {\it e.g.},  
\cite{SleighNijCaud,Petrera-Vermeeren,CSV2024}, together with a Hamiltonian counterpart
\cite{Caudrelier-Stoppato}.

We show that the Lagrangian two-forms for the LL and KN generating systems possess the ``double-zero'' property \cite{SleighNijCaud}: their exterior derivatives ${\rm d}\mathsf{L}$ admit an off-shell factorisation, the factors of which are the off-shell forms of the multiform EL equations. Consequently, both the exterior derivative and its variation vanish on the common solutions space of the multiform EL equations, leading to  the multiform variational structures together with the closure relation. For related developments of the double-zero property, see \cite{Petrera-Vermeeren, Ferapontov-Vermeeren,Richardson-Vermeeren}.

The paper is organised as follows. Section~\ref{sec:2} reviews the two-spin
representations of the LL and KN equations and their Lagrangian
formulations. Section~\ref{sec:3} presents the system of generating PDEs
for the LL hierarchy, proves its multidimensional consistency,
and constructs its Lagrangian multiform. Section~\ref{sec:4} develops the
corresponding spin-zero construction associated with the KN
hierarchy. Section~\ref{sec:5} contains concluding remarks and perspectives. Appendix~\ref{app:1} collects
the projective spin parametrisations, the induced $\mathrm{PGL}(2)$ action, and the identities used in the main text.

\section{Two-spin forms and Lagrangians for LL and KN}\label{sec:2}
In this section, we review a coupled ``two-spin" form of the Landau--Lifschitz (LL) equation as well as the Krichever--Novikov (KN) equation, and collect useful notations and ingredients needed in the rest of the paper. The two-spin form (see, for instance, \cite[\S 2.3.6]{Sok1}) allows us to treat the KN equation as the  ``spin-zero'' case,  {\it i.e.},  $\bS^2 =\bS\cdot\bS= 0$, of the LL equation, as hinted in \cite{Guil} and explicitly shown in \cite{dpN, Skry1}. We also present the Lagrangians of LL and KN in a common spin form.

Throughout the paper, we will use elliptic functions encoded in a $3\times 3$ diagonal matrix 
\begin{equation} \label{eq:bwx}
    \bw(x)
={\rm diag}\left(w_1(x),w_2(x),w_3(x)\right)\ ,
\end{equation}  
the entries of which are given by
\be \label{eq:w} 
w_j(x)= 
\frac{\sg(x+\omega_j)}{\sg(x)\,\sg(\omega_j)} e^{-\zeta(\omega_j) x}\,,\quad  j=1,2,3\,, 
\ee
in which $\omega_j$ are the half (quasi-)periods of the 
Weierstrass $\sigma$- and $\zeta$-functions, where $\omega_3=-\omega_1-\omega_2$. 
These functions, as is well known in the literature (see e.g. \cite{Skly1982}) obey the important relation 
\be\label{eq:wwrel} 
w_i(\alpha-\beta)\,w_k(\beta-\gamma)=w_i(\alpha-\gm)\,w_j(\beta-\gm)+w_j(\alpha-\beta)\,w_k(\alpha-\gm)\ ,  \ee for $i,j,k=1,2,3~ {\rm cycl.}$. In particular, the elliptic functions obey 
\begin{equation} \label{eq:ellipw}w_j(x)^2=\wp(x)-e_j\ , \quad \wp'(x)^2
=4(\wp(x)-e_1)
  (\wp(x)-e_2)
  (\wp(x)-e_3)\  , \end{equation} 
 where $ e_j=\wp(\omega_j)$ are the branch points subject to $\sum_{j=1}^3 e_j=0$. The branch $\wp'(x) = -2w_1(x)w_2(x)w_3(x)$ is used throughout the paper.

\subsection{The LL case: Lax pair and Lagrangian} \label{sec:21}
Let us start with the Sklyanin type Lax pair \cite{Skly79} \begin{equation}\label{eq:LLLax} 
\vf_x=i(\bW\bS)\cdot\boldsymbol{\sigma}\vf\ , 
\quad \vf_t=i\left(\bV\bS+\bW\bT\right)\cdot\boldsymbol{\sigma}\vf\  , 
\end{equation}
($i$ being the imaginary unit), involving two  spin vectors  $\bS= (S_1,S_2, S_3)$ and $ \bT = (T_1, T_2, T_3)$ subject to the constraint 
\begin{equation}\label{eq:ST0}
    \bS \cdot \bT = 1\,.
\end{equation}
Here, $\bW: =\bw(\kp)$, $\bV:= -\bw'(\kp)$, and 
$    \boldsymbol{\sigma} := \left(\sigma_1\,,\sigma_2\,,\sigma_3 \right)$ with $\sigma_1,\sigma_2,\sigma_3$ being the standard Pauli matrices obeying 
$[\sigma_j,\sigma_k]=2i\,\varepsilon_{jkl}\sigma_l$ (with $\varepsilon_{jkl}$ being the standard  
Levi-Civita symbol)\footnote{Since $w_j'(\kp)=-w_k(\kp)w_l(\kp)$,  $\bV= {\rm diag}\left(w_2(\kp) w_3(\kp)\,,w_1(\kp) w_3(\kp)\,,w_1(\kp) w_2(\kp)\right)$. }.

Let $\bJ: = {\rm diag}\left(J_1, J_2, J_3\right)$ be the matrix of anisotropy, and \begin{equation}\label{eq:jjee}
    J_k^2-J_l^2 =e_l-e_k \,, \quad k,l =1,2,3\,. 
\end{equation} These relations are compatible with a genus-$1$ elliptic curve, {\it i.e.}, \eqref{eq:ellipw},  and can be solved by   $J_j=w_j(\kp_0)$ with  $3\wp(\kp_0) = \sum_j J_j^2$. Note that there is another parametrisation of \eqref{eq:jjee} using the Jacobi elliptic functions \cite{FT}.   
The compatibility of \eqref{eq:LLLax} yields the relation 
\begin{equation}(\bW\bS)_t=\left(\bV\bS+\bW\bT\right)_x+2(\bW\bS)\times\left(\bV\bS+\bW\bT\right)\  . 
\end{equation}    
Using the relations 
\begin{equation} 
 (\bW\bS)\times(\bV\bS)=\bW(\bJ^2\bS\times\bS)\ ,   \quad (\bW\bS)\times(\bW\bT)= \bV(\bS\times\bT)\  , 
\end{equation}
we get the following system  (having eliminated the spectral parameter): 
\bse\label{eq:LLsyst} \begin{align}
  \bS_t & = \bT_x-2 \bS\times\bJ^2\bS\  , \label{eq:LLsysta}   \\ 
   \bS_x & = 2 \bT\times\bS\  . \label{eq:LLsystb} 
\end{align}\ese 
From 
\eqref{eq:LLsystb},   $\partial_x(\bS^2)=0$, and from \eqref{eq:ST0} and \eqref{eq:LLsysta},   $\partial_t(\bS^2)=2 \partial_x (\bS \cdot \bT) =0$. This implies that the (square) spin length is a constant: $\bS^2 = s$. The LL and KN equations correspond respectively to the  $s\neq 0$ and $s=0$ cases.    

For $s\neq 0$, without loss of generality, we choose the normalisation $s=1$. It follows from 
 \eqref{eq:LLsystb} that 
\begin{equation} 
\label{eq:SSTrel} 
\bS\times\bS_x=2(\bS^2)\bT-2(\bS\cdot\bT)\bS\ \implies
\bT= \frac{\bS\times 
\bS_x}{2} + \bS \  , \quad |\bT|^2 = 1+\frac{|\bS_x|^2}{4}\,,
\end{equation} 
which yields the LL equation in the form 
\begin{equation}\label{eq:LLsc}
    \bS_t= \tfrac{1}{2}\bS\times\bS_{xx}+\bS_x-2\bS\times(\bJ^2\bS) \stackrel{\xi = x+t, \tau =t}{\implies} \bS_\tau= \tfrac{1}{2}\bS\times\bS_{\xi\xi}-2\bS\times(\bJ^2\bS)\ .    
\end{equation}    

\begin{rmk}
In \eqref{eq:LLsc}, the term with $\bS_x$ is absorbed by a redefinition of the space- and time-variables. Note that the shift $\bT\mapsto\bT+\gamma\bS$ preserves \eqref{eq:LLsystb} and sends $\bS\cdot\bT\mapsto\bS\cdot\bT+\gamma s$. Therefore, when $s \neq0$, the normalisation $\bS\cdot\bT=1$ \eqref{eq:ST0} fixes the coefficient of $\bS_x$ to $1$; for general $c=\bS\cdot\bT$ one gets $c\bS_x$  and $\xi=x+ct$ in \eqref{eq:LLsc}.  Also note $\bT^2=1+\tfrac14 \bS_x^2$ is not constant here, unlike the convention $\bT^2=1$ used in Section \ref{sec:3}.  
\end{rmk}

A Lagrangian for the LL equation in the  frame $(\xi = x+t, \tau =t)$ 
can be written as\footnote{The Lagrangian \eqref{eq:LLLagr} was given 
in \cite{JevPap1979}, see also \cite{Klauder}, but only in the isotropic case ($\bJ=\bI$), where it was referred to as the Doering--Gilbert Lagrangian, but the reference 
to \cite{Doering} and \cite{Gilbert} was only found in \cite{ValLax}, 
which also uses the kinetic part of the Lagrangian as a gyroscopic term . } (we keep using $x,t$ instead of $\xi,\tau$)
\begin{equation}\label{eq:LLLagr} 
\mathcal{L}=\frac{(\bS\times \bS_t)\cdot\mbe}{1+\bS\cdot\mbe}+\tfrac{1}{4}\bS_x^2+(\bJ\bS)^2+\lambda(\bS^2-1)\,,
\end{equation}
where $\mbe$ is an arbitrary fixed unit vector, and $\lambda$ is a Lagrange multiplier.  The
EL equation gives $\bS^2=1$ by varying $\lambda$, and 
\begin{equation}\label{eq:LLEL}
\bS\times\frac{\dd\mathcal{L}}{\dd\bS}=\bS_t-\tfrac{1}{2}\bS\times \bS_{xx}
+2\bS\times(\bJ^2\bS)=0\ ,
\end{equation}
or equivalently $\dd\mathcal{L}/\dd\bS\propto \bS$.
In the above derivation, we have 
\begin{align*} 
& \frac{\dd}{\dd\bS} \frac{(\bS\times\bS_t)\cdot\mbe}{1+\bS\cdot\mbe}=
\frac{2\bS_t\times\mbe}{1+\bS\cdot\mbe}-
\frac{(\bS\times\bS_t)\cdot\mbe}{(1+\bS\cdot\mbe)^2}\mbe+
\frac{(\bS_t\cdot\mbe)\,\mbe\times\bS}{(1+\bS\cdot\mbe)^2} \\ 
& =\frac{(2+\bS\cdot\mbe)\,\bS_t\times\mbe-\bS\times\bS_t}{(1+\bS\cdot\mbe)^2}\implies \bS\times \frac{\dd}{\dd\bS} \frac{(\bS\times\bS_t)\cdot\mbe}{1+\bS\cdot\mbe}=\bS_t\ , 
\end{align*} 
where the second step uses the following identity 
\[ \left((\bS\times\bS_t)\times\mbe \right)\times\mbe =
\left((\bS\times\bS_t)\cdot\mbe \right)\,\mbe-\bS\times\bS_t = (\bS\cdot\mbe)\,\bS_t\times\mbe 
-(\bS_t\cdot\mbe)\,\bS\times\mbe\  . \] 

    In terms of projective coordinates $u,v \in {\bf P}^1$ with $u\neq v$, the unit spin vector $\bS$ can be expressed as 
\begin{equation}\label{eq:Sspinrep} 
\bS(u,v):=\frac{1}{v-u}\left(uv-1, -i(uv+1), u+v\right)\,.   \end{equation} 
Some elementary properties of this representation are given in Appendix 
\ref{app:1}. 
Using ${\bf e} = \bS(a,b)$ as the unit vector parametrised by $(a,b)$, where $a$ and $b$ are arbitrary fixed parameters such that $a\neq b$, then we have the following identities: 
\begin{equation} \label{eq:Lagrid} 
\frac{\mbe\cdot(\bS\times\bS_t)}{1+\mbe\cdot\bS}=\frac{i(u_t+v_t)}{v-u}+i\pl_t\log\frac{u-b}{v-a}\ , \quad \bS_x^2=\frac{4u_xv_x}{(v-u)^2}\ , 
\end{equation}  
leading to the Lagrangian \eqref{eq:LLLagr} in the form 
\begin{equation}\label{eq:Luv}
\mathcal{L}(u,v)=    \frac{i(u_t+v_t)}{v-u}
+\frac{u_xv_x+ h(u,v)}{(v-u)^2} + i\,\partial_t\log\frac{u-b}{v-a}\,, 
\end{equation}
where $h(u,v)$ is a symmetric polynomial in $u,v$:
\begin{equation}
h(u,v):=    J_1^2(uv-1)^2-J_2^2(uv+1)^2+J_3^2(u+v)^2\,.
\end{equation}
Note that the parameters $a,b$ coming from the vector $\mbe$ only appear in a total derivative term in \eqref{eq:Luv} which corresponds to null Lagrangian term, and hence the Lagrangian is essentially independent of the choice 
of $\mbe$. 
The EL equation for $\mathcal{L}(u,v)$ gives a coupled elliptic system of generalised nonlinear Schr\"odinger (or AKNS) type~\cite{ASY}
\begin{subequations}
    \begin{align}
-2i\,u_t
&=
u_{xx}
+\frac{2\bigl(u_x^2+h(u,v)\bigr)}{v-u}
-h_v(u,v)\,,\\
2i\,v_t
&=
v_{xx}
-\frac{2\bigl(v_x^2+h(u,v)\bigr)}{v-u}
-h_u(u,v)\,.
\end{align}
\end{subequations}

When $ v = -\frac{1}{\ol{u}}$ with $\ol{u}$ being the complex conjugate of 
$u$, the spin vector $\bS(u,v) $ is real and $u$ is in a usual stereographic form
\be u = \frac{S_1 + i\,S_2}{1+S_3}\,,\ee
satisfying
\be
i u_t+\frac12u_{xx}
-\frac{\ol{u}\,u_x^{\,2}}{1+|u|^2}
+\frac{
(J^2_1-J^2_2)(u^3-\ol{u})
+(2J^2_3-J^2_1-J^2_2)\,u(1-|u|^2)
}{1+|u|^2}
=0\,,  \ee
which is the nonlinear Schr\"odinger type of equation associated with the LL equation. 

\subsection{The KN case: spin form and Lagrangian}\label{sec:22}

Take the spin-zero case,  {\it i.e.},  $\bS^2 =0$, in which the spin vector is necessarily complex-valued and the inversion \eqref{eq:SSTrel} breaks down as $\bT$ cannot be solved from \eqref{eq:LLsystb} alone. It is convenient to strip away the
factors $i$ in the Lax pair \eqref{eq:LLLax} (or, equivalently, to perform the imaginary scaling $ix\to x$,
$it\to t$), so that \eqref{eq:LLLax} is replaced by
\begin{equation}\label{eq:KNLax}
\vf_x=(\bW\bS)\cdot\boldsymbol{\sigma}\,\vf\ ,\quad
\vf_t=\left(\bV\bS+\bW\bT\right)\cdot\boldsymbol{\sigma}\,\vf\ .
\end{equation}
The compatibility gives, in the same manner as before,
\bse\label{eq:KNsyst}\begin{align}
\bS_t&=\bT_x+2i\,\bS\times\bJ^2\bS\ ,\label{eq:KNsysta}\\
\bS_x&=2i\,\bS\times\bT\, . \label{eq:KNsystb}
\end{align}
\ese

From \eqref{eq:KNsystb} together with the constraints $ \bS^2=0$, $\bS\cdot\bT=1$, we have
\begin{equation}\label{eq:KNcross}
\bS\times\bS_x=2i(\bS\cdot\bT)\bS=2i\,\bS\ ,\quad \bS_x^2=-4(\bS\times\bT)^2=4(\bS\cdot\bT)^2=4\,.
\end{equation}
One can determine $\bT$ by employing \eqref{eq:KNsysta}. Comparing \eqref{eq:KNsystb} with 
\be \bS\times\bS_{xx}=2i\,\bS_x\ ,
\ee
which is a result of \eqref{eq:KNcross}, $\bT$ can be put generically as
\be \bT = -\tfrac14 \bS_{xx} + \gamma \,\bS\,  \stackrel{\text{\eqref{eq:KNsysta}}}{\implies} \bS_t = -\tfrac14 \bS_{xxx} + \gamma_x \,\bS\,+\gamma \,\bS_x +2i\,\bS\times\bJ^2\bS\, ,
\ee
preserving $\bS\cdot \bT =1$, where $\gamma:=\gamma(x,t)$ is a function to be determined. Using the above expression of $\bS_t$, together with $\bS_x\cdot \bS_{xt}=0 $ and $\bS_x\cdot \bS_{xxxx} = -\tfrac32 (\bS^2_{xx})_x$ (both as results of $\bS_x^2 =4$), one gets
\be
\label{eq:KNT} 
-\tfrac14 \bS_x\cdot \bS_{xxxx} +8\gamma_x +2 (\bS\cdot \bJ^2\bS)_x =0\,
 \implies
\gamma = -\tfrac{3}{64}\bS^2_{xx} -\tfrac{1}{4}\bS\cdot \bJ^2\bS+ c(t)\,, 
\ee
where $c(t)$ is a ``constant of integration" independent of $x$. This leads to an expression of $\bT$, which,
together with \eqref{eq:KNsysta}, amounts to a scalar equation 
\be\label{eq:SKN}
\bS_x\cdot \bS_t =\tfrac{1}{16}\bS^2_{xx}  +3\bS\cdot \bJ^2\bS+4 c(t)\,. \ee
where $\bS^2_{xx} +\bS_x\cdot \bS_{xxx} =0$ as a result of $\bS_x^2=4$ is used. 

By an explicit derivation given in Appendix \ref{app:inf},  $\bS$ subject to \eqref{eq:KNcross} can be parametrised, up to a $\rm{PGL}(2)$ transformation, by a non-degenerate projective curve $u \in {\bf P}^1$, $u_x\neq 0$,
\begin{equation}\label{eq:S0}
\bS=\bS_0(u)=\frac{1}{u_x}\left(u^2-1,\,-i(u^2+1),\,2u\right)\,.
\end{equation}
This parametrisation gives \be
\bS_t\cdot \bS_x = 4 \frac{u_t}{u_x}\,,\quad \bS^2_{xx}  = 8\,S(u)\,,\quad \bS\cdot \bJ^2 \bS =P(u)\,,
\ee
where 
\be
S(u) = \frac{u_{xxx}}{u_x} - \tfrac32 \frac{u_{xx}^2}{u_x^2}\,,\quad P(u) = \frac{1}{u_x^2}\left(
J_1^2(u^2-1)^2-J_2^2(u^2+1)^2+4J_3^2u^2
\right)\,,
\ee
$S(u)$ is the Schwarzian derivative of $u$. Then \eqref{eq:SKN}  leads to \be \label{eq:KNaa}
4\frac{u_t}{u_x}= \frac{1}{2}S(u)+3P(u)+c(t)\,,
\ee
which, up to a change of coordinates $(x,t)\to(\xi, \tau)$ such that $ \xi= x+C(t)$, $\tau =t$, $C'(t) =c(t)/4$, corresponds to the KN equation \cite{KN}. For this reason, we refer to \eqref{eq:SKN} as the spin-zero form of KN. In the isotropic case: $J_1=J_2=J_3$, $P(u) \equiv 0$, and \eqref{eq:KNaa} reduces to the Schwarzian KdV equation.

It follows from the following identities
\be
\frac{\dd}{\dd u}\frac{u_t}{u_x}=\frac{2}{u_x}\pl_x\!\left(\frac{u_t}{u_x}\right)\,,\quad
\frac{\dd S(u)}{\dd u}=-\frac{1}{u_x}\pl_x S(u)\,,\quad
\frac{\dd}{\dd u}P(u)=\frac{3}{u_x}\pl_x P(u)\,,
\ee
that a Lagrangian for the KN equation \eqref{eq:KNaa} can be written as (see also \cite{verm, mokh2})
\be\label{eq:KNLagr}
\mathcal L^{\rm{KN}}=2i\left(\frac{u_t}{u_x}+\frac14 S(u)-\frac12 P(u)\right)\,\implies
\frac{\delta\mathcal L^{\rm{KN}}}{\delta u}=\frac{i}{u_x}\,\pl_x\!\left(4\frac{u_t}{u_x}-\frac12 S(u)-3P(u)\right)\, ,\ee
whose EL equation gives the $x$-differentiated KN equation. Integration produces an arbitrary function of \(t\), which can be removed. Note that the variational derivatives of the basic $\rm{PGL}(2)$-differential invariants, {\it i.e.}, $u_t/u_x$ and $S(u)$, reproduce the invariants themselves, and this feature is also shared in the discrete setting
\cite{ZhangPengNij}. 

\begin{rmk}
It follows from the parametrisation \eqref{eq:S0} that   
\be\label{eq:Sut} 
\bS\times \bS_t = 2i \frac{u_t}{u_x}\bS \implies \dfrac{\mbe\cdot(\bS\times\bS_t)}{\mbe\cdot\bS}=2i\dfrac{u_t}{u_x}\,,
\ee
where $\mbe$ is any fixed vector with $\mbe\cdot \bS\neq 0$. Thus, the Lagrangian $\mathcal L^{\rm{KN}}$ can be written in terms of $\bS$ as 
\begin{equation}\label{eq:KNspinLagr}
{\bf L}=\frac{(\bS\times\bS_t)\cdot\mbe}{\mbe\cdot\bS}
+\tfrac{i}{16}\bS_{xx}^2-i(\bJ\bS)^2\ , \quad \mathcal L^{\rm{KN}}=:{\bf L}  \vert_{\bS = \bS_0(u)}\,.
\end{equation}
We stress that  the identification between ${\bf L}$ and 
$\mathcal{L}^{\rm KN}$ in  \eqref{eq:KNspinLagr} is just an equality based on \eqref{eq:S0}, and that $\bf L$ alone is not a Lagrangian for the KN equation. Indeed, varying $\bf L$
gives
\be
 \frac{\delta \bf L}{\delta\bS}
=\frac{\bS_t\times\mbe}{\mbe\cdot\bS}-\mbe^2\frac{\bS\times\bS_t}{(\mbe\cdot\bS)^2}
+\frac{i}{8}\bS_{xxxx}-2i\bJ^2\bS\ ,  
\ee
which reproduces the KN equation provided that the two additional constraints $\bS^2=0$, $\bS_x^2=4$ are
imposed. 
These constraints can be imposed by the amendment  
\be
{\bf L} \to {\bf L} + \lambda \bS^2 + \mu (\bS_x^2-4)\ee
with two Lagrange multipliers $\lambda, \mu$. The EL equation gives  $\bS^2=0$, $\bS_x^2=4$, thus essentially fixing $\bS\times \bS_x = 2i \bS$ and $\bS=\bS_0(u)$,  by varying $\mathbf L$ with respect to $\lambda$ and $\mu$ respectively, and 
\be\label{eq:KNLLS}
\frac{\delta \bf L}{\delta\bS}=
\frac{\bS_t\times\mbe}{\mbe\cdot\bS}-\mbe^2\frac{\bS\times\bS_t}{(\mbe\cdot\bS)^2}
+\frac{i}{8}\bS_{xxxx}-2i\bJ^2\bS+2\lambda\bS
-2\pl_x(\mu\bS_{x})=0\ .
\ee
By taking a dot product with $\bS$ and $\bS_x$  yields the $x$-differentiation of the spin-form KN equation \eqref{eq:SKN}. 
\end{rmk}

\section{Generating PDEs and Lagrangian multiforms for the LL hierarchy} \label{sec:3}

In this section we rewrite the LL hierarchy in terms of the 
relevant Miwa variables, which are parameter-dependent variables $X_\alpha,X_\beta, \cdots$ 
whose vector fields $\pl_\alpha,\pl_\beta,\cdots$ can be expanded in terms of 
a power series of those variables with as coefficients the vector fields of the 
higher-time variables in the hierarchy. The corresponding representation of the hierarchy 
turns out to be much simpler than its explicit realisation (e.g., through a recursion 
operator), and in some sense more fundamental. In fact, the hierarchy is fully covariant 
with respect to the Miwa variables. Furthermore, the multidimensional consistency (MDC), 
{\it i.e.}, the commutativity of the higher-order time-flows, is much easier to establish in the 
Miwa variables representation. 

\subsection{Generating PDEs: Lax pair and multidimensional consistency} 
\setcounter{equation}{1}
Our starting point is the zero-curvature Lax pair 
\begin{align}\label{eq:LLhierLax} 
\partial_\alpha\vf=i (\bw(\kp-\alpha)\bS)\cdot\boldsymbol{\sg}\,\vf\ , \quad 
\partial_\beta\vf=i (\bw(\kp-\beta)\bT)\cdot\boldsymbol{\sg}\,\vf\ ,  \tag{3.1a}
\end{align}
involving two spin vectors  $\bS= (S_1,S_2, S_3)$ and $ \bT = (T_1, T_2, T_3)$. Here, $\partial_\alpha$, $\partial_\beta$, as said above, denote derivatives with respect to some Miwa variables $X_\alpha$, $X_\beta$:
\be
\partial_\alpha :=\frac{\partial}{\partial{X_\alpha}}\,,\quad \partial_\beta :=\frac{\partial}{\partial{X_\beta}}\,,
\ee
which are associated with the 
parameters\footnote{It is an important aspect of Miwa variables $X_\alpha$  
that they depend on a parameter $\alpha$, which in a different context plays the role of a lattice parameter of an underlying discrete structure, cf. e.g. \cite{Miwa}. } $\alpha$ and $\beta$ that appear in the Lax equations. 
The $3\times 3$ diagonal matrix $\bw$ is given in \eqref{eq:bwx}, and $    \boldsymbol{\sigma} := \left(\sigma_1\,,\sigma_2\,,\sigma_3 \right)$.  

The Zakharov-Shabat type compatibility of the Lax pair  \eqref{eq:LLhierLax} gives
\be (\bw(\kp-\alpha)\pl_\beta\bS)\cdot\boldsymbol{\sg}+i[ (\bw(\kp-\alpha)\bS\cdot\boldsymbol{\sg}, (\bw(\kp-\beta)\bT\cdot\boldsymbol{\sg}]  = 
 (\bw(\kp-\beta)\pl_\alpha\bT)\cdot\boldsymbol{\sg}\ ,   \ee
which together with \eqref{eq:wwrel}, yields the following 
coupled system of equations: 
\bse\label{eq:LLhiersyst}\be\label{eq:LLhiersysta} 
\partial_\beta\bS=2\bS\times(\bw(\alpha-\beta)\bT)\ , \quad    
\partial_\alpha\bT=2\bT\times(\bw(\beta-\alpha)\bS)\ . 
\ee
The system \eqref{eq:LLhiersysta} is referred to as the {\em generating PDEs} for the LL hierarchy. It was essentially given already in \cite{Cher81} (cf. eq. ($10$) 
of that reference), but with fixed anisotropy $\bJ=\bw(\alpha-\beta)$, whereas the ($\alpha,\beta$)-parameter dependence is essential to regard it as a hierarchy generating system (see Remark \ref{rmk:gLL} below), as in \cite{NijPap} 
(cf. paragraph $5$ of that article). Let us make this somewhat more explicit through the 
notion of multidimensional consistency. 

In principle, we can add an additional direction to the space of Miwa variables associated with  
a parameter, generically denoted by $\gamma$, and a  spin vector $\bU$, 
such that the expanded system includes 
\[\partial_\gamma\vf=i(\bw(\kp-\gamma)\bU)\cdot\boldsymbol{\sigma}\,\vf\,,   \tag{3.1b}\]
leading to the following additional equations
\begin{align}
& \partial_\beta\bU=2\bU\times(\bw(\gamma-\beta)\bT)\ , \quad    
\partial_\alpha\bU=2\bU\times(\bw(\gamma-\alpha)\bS)\ , \label{eq:LLhiersystb} \\ 
& \partial_\gamma\bS=2\bS\times(\bw(\alpha-\gamma)\bU)\ , \quad    
\partial_\gamma\bT=2\bT\times(\bw(\beta-\gamma)\bU)\ .  \label{eq:LLhiersystc} 
\end{align}\ese 

\begin{theorem}
    The system \eqref{eq:LLhiersyst} is multidimensionally 
consistent (MDC), {\it i.e.}, for generic parameters $\alpha,\beta,\gamma$,
the equations are compatible under cross-differentiation in the
corresponding Miwa variables:
\be
[\partial_\gamma,\partial_\beta]\bS
=
[\partial_\alpha,\partial_\gamma]\bT
=
[\partial_\beta,\partial_\alpha]\bU
=
0\,.
\ee
The system extends consistently to an arbitrary
number of independent Miwa variables.
\end{theorem}  

\noindent{\bf Proof:} Consider $\partial_\gm(\partial_\beta\bS)-\partial_\beta(\partial_\gm\bS)$ and 
apply \eqref{eq:LLhiersysta} and \eqref{eq:LLhiersystc} successively, then
\begin{align*} 
\tfrac{1}{4}[\pl_\gm,\pl_\beta]\bS &= \bS\times\left[ \bw(\alpha-\beta)\left(\bT\times
(\bw(\beta-\gm)\bU)\right)\right] - \bS\times\left[ \bw(\alpha-\gm)\left(\bU\times 
(\bw(\gm-\beta)\bT)\right)\right] \\ 
& \quad +\left( \bS\times(\bw(\alpha-\gm)\bU)\right)\times(\bw(\alpha-\beta)\bT) -
\left(\bS\times(\bw(\alpha-\beta)\bT\right)\times(\bw(\alpha-\gm)\bU)\ . 
\end{align*} 
Using the relation \eqref{eq:wwrel} 
the first two terms at the r.h.s. give \[\bS\times\left[(\bw(\alpha-\beta)\bT)\times 
(\bw(\alpha-\gm)\bU)\right]\,,\] so that 
\begin{align*}
\tfrac{1}{4}[\pl_\gm,\pl_\beta]\bS &=\bS\times\left[(\bw(\alpha-\beta)\bT)\times 
(\bw(\alpha-\gm)\bU)\right] +\left( \bS\times(\bw(\alpha-\gm)\bU)\right)\times(\bw(\alpha-\beta)\bT)  \\ 
& \quad -
\left(\bS\times(\bw(\alpha-\beta)\bT\right)\times(\bw(\alpha-\gm)\bU) =0\,,
\end{align*} 
where the Jacobi identity of the cross product is used.  Similarly all the other cross-differentiation commutators of $\bS,\bT$ and $\bU$ vanish. \null\hfill $\square$
\medskip

Note that the MDC property of \eqref{eq:LLhiersyst} is valid for spins of arbitrary  length. For the two-spin system \eqref{eq:LLhiersysta}, using $\bS^2=1$, one can eliminate $\bT$  to get a PDE for $\bS$, and {\em vice versa}. 
From the first of the two equations \eqref{eq:LLhiersysta} we can obtain
\begin{equation}\label{eq:JT} 
\bJ_{\alpha,\beta}\bT=\Gamma\bS-\tfrac{1}{2}\bS\times\partial_\beta\bS\  ,\quad 
\pl_\alpha \left(\bJ_{\alpha,\beta}\bT\right) =-\wp'(\alpha-\beta)\bS\times \left(
\bJ_{\alpha,\beta}^{-2}\bJ_{\alpha,\beta}\bT
\right)\,,\end{equation} 
where
\be 
\bJ_{\alpha,\beta} := \bw(\alpha-\beta)\,,\quad \Gamma:=\bS\cdot\bJ_{\alpha,\beta}\bT\,,
\ee
and the second equation in \eqref{eq:JT} is obtained using the second equation  of \eqref{eq:LLhiersysta}. Substituting the first expression of \eqref{eq:JT} into its second equation, we obtain
\bse\label{eq:genLLeq}
\begin{align}\label{eq:genLLeqa}
\pl_\alpha\left( \Gamma\bS-\tfrac{1}{2}\bS\times\pl_\beta\bS\right)=& \frac{\wp'(\alpha-\beta)}{2}\left[ 
\bS\times \left(\bJ_{\alpha,\beta}^{-2}\bS\times \pl_\beta\bS\right)
-2\Gamma\bS\times\left(\bJ_{\alpha,\beta}^{-2}\bS\right)
\right]\,, \\    \label{eq:genLLeqb} \pl_\alpha\Gamma =& \tfrac{1}{2}\bS\cdot\left((\pl_\alpha\bS)\times(\pl_\beta\bS)\right)\  , 
\end{align}
\ese
for the scalar quantity $\Gamma$ and the single spin vector $\bS$. Note that the relation 
\eqref{eq:genLLeqb} is implicit in the vectorial equation \eqref{eq:genLLeqa} by taking the dot product with $\bS$ (hence, is redundant). 
One can further eliminate $\Gamma$ in the above system: by expanding \eqref{eq:LLhiersysta} as
\begin{equation}
\left[\pl_\alpha\Gamma - \frac{1}{2}\bS\cdot\left(\pl_\alpha\bS\times \pl_\beta\bS \right)\right]\cdot \bS= {\bf Q} -\Gamma\,  {\bf R} 
\stackrel{\text{\eqref{eq:genLLeqb}}}{\implies} 
\Gamma = \frac{{\bf Q}\cdot {\bf R}}{{\bf R}^2}\,,     
\end{equation}
where
\[{\bf R} =\pl_\alpha \bS + \wp'(\alpha-\beta) \bS\times \bJ_{\alpha,\beta}^{-2}\bS\,,\quad  {\bf Q} = \frac{1}{2}\bS\times \left[
\pl_\alpha\pl_\beta\bS
+\wp'(\alpha-\beta)\bJ_{\alpha,\beta}^{-2}\left(\bS\times \pl_\beta\bS\right)\right]\,, \]
with ${\bf Q}\cdot{\bS} = {\bf R}\cdot{\bS} = 0 $, 
we obtain the following system for $\bS$ only
\be\label{eq:genRQS}
\pl_\alpha\left(\frac{{\bf Q}\cdot {\bf R}}{{\bf R}^2}\right) = \frac{1}{2}\bS\cdot\left(\pl_\alpha\bS\times \pl_\beta\bS \right) \,,\quad {\bf R}\times {\bf Q} = 0\,,\quad \bS^2 =1\,.
\ee
In a similar way we can eliminate $\bU$, and any other spin variables, by
combining with \eqref{eq:LLhiersystb} and \eqref{eq:LLhiersystc}, bringing in the derivative $\pl_\gamma$.

\begin{rmk}\label{rmk:gLL}
The usual LL hierarchy can be recovered formally from the above generating
system using a systematic expansion by  coalescing the parameters. Fix $\bS^2=\bT^2=1$, and let 
$\delta=\beta-\alpha$. Introduce ``time" variables $t_1=x,t_2=t,t_3,\ldots$
through the formal expansion  
\be
\pl_\alpha=\pl_x,
\quad
\pl_\beta=\pl_x+\delta\pl_{t_2}
+\delta^2\pl_{t_3}+\cdots.
\ee
Consider the Lax representation \eqref{eq:LLhierLax}, keeping its first
equation as the base linear problem and expanding the second in powers
of $\delta$. We use
\[ w_i(\kappa-\beta)=w_i(\kappa-\alpha)\left(1-\delta \tfrac{1}{2} \frac{\wp'(\kappa-\alpha)}{\wp(\kappa-\alpha)-e_i} +\mathcal{O}(\delta^2) \right) \ , \quad  \bT=\bS+\delta\bS'+\mathcal{O}(\delta^2) \ , \]
where $e_i=\wp(\omega_i)$ and $\bS'$ is a three-component vector given by 
\[ \bS'=(\bS\cdot\bS')\bS+\tfrac{1}{2}\bS\times\pl_x\bS\  ,\quad \bS\cdot\bS'=0\,, \] 
which follows from \eqref{eq:JT} using \[\bJ_{\alpha,\beta}=-\frac{1}{\delta}{\rm diag}(1,1,1)+\frac{\delta}{2}\,{\rm diag}(e_1,e_2,e_3)+\mathcal{O}(\delta^3)\,,\] and
$ \bS^2 =\bT^2=1$, to obtain the Lax Pair 
\begin{align}\label{eq:LLalphaLax} 
\partial_x\vf=i (\bw(\kp-\alpha)\bS)\cdot\boldsymbol{\sg}\,\vf\ , \quad 
\partial_t\vf=i\left[\bv(\kappa-\alpha)\bS+ \bw(\kp-\alpha)\bS'\right]\cdot\boldsymbol{\sg}\,\vf\ , 
\end{align}which is precisely the Sklyanin Lax pair for the LL equation \cite{Skly79}. The higher coefficients of $\bT$ can be determined recursively by the generating system together with $\bT^2=1$, and the corresponding coefficients of the second linear problem \eqref{eq:LLhierLax} provide Lax pairs of higher-order flows in the LL hierarchy. 
Alternatively, the LL equation and its higher-order analogues can be obtained by a similar expansion technique directly to the generating system \eqref{eq:genRQS}.  
\end{rmk}

\subsection{Lagrangian multiform structure} \label{sec:32}

Consider now the Lagrangian 
\begin{align}\label{eq:STLagr} 
\mathcal{L}_{\alpha,\beta}(\bS,\bT;\lambda_{\alpha,\beta},\lambda_{\beta,\alpha})=&  \frac{(\bS\times\pl_\beta\bS)\cdot\mbe}{1+\bS\cdot\mbe} - 
\frac{(\bT\times\pl_\alpha\bT)\cdot\mbe}{1+\bT\cdot\mbe}-2\bS\cdot(\bw(\alpha-\beta)\bT)\  ,  
\nonumber \\ 
& + \lambda_{\alpha,\beta}(\bS^2-1)-\lambda_{\beta,\alpha}(\bT^2-1)\ , 
\end{align}
in which $\lambda_{\alpha,\beta}$ and $\lambda_{\beta,\alpha}$ are two separate 
Lagrange multipliers, and where $\mbe$ is, once again, a fixed unit vector.  Varying \eqref{eq:STLagr} 
with respect to $\bS$ and $\bT$ independently yields the coupled system of 
equations \eqref{eq:LLhiersysta}. In fact, following the same derivation as for the usual 
LL system in Section \ref{sec:21}, we obtain 
\[ \bS\times\frac{\dd\mathcal{L}_{\alpha,\beta}}{\dd\bS}=\pl_\beta\bS-2\bS\times(\bw(\alpha-\beta)\bT)=0\ , \quad 
\bT\times\frac{\dd\mathcal{L}_{\alpha,\beta}}{\dd\bT}=-\pl_\alpha\bT-2\bT\times(\bw(\alpha-\beta)\bS)=0\ , \] 
which is the system \eqref{eq:LLhiersysta}. Note that the Lagrange multiplier terms 
do not affect the derivation of the system \eqref{eq:LLhiersyst}, but do affect the intermediate form, which reads
\bse\label{eq:ELs} \begin{align}
\frac{\dd\mathcal{L}_{\alpha,\beta}}{\dd\bS} &= 
\frac{(2+\mbe\cdot\bS)\bS_\beta\times\mbe-\bS\times\bS_\beta}{(1+\mbe\cdot\bS)^2}-2\bJ_{\alpha,\beta}\bT+2\lambda_{\alpha,\beta}\bS\ ,  \\ 
\frac{\dd\mathcal{L}_{\alpha,\beta}}{\dd\bT} &= \frac{\bT\times\bT_\alpha-(2+\mbe\cdot\bT)\bT_\alpha\times\mbe}{(1+\mbe\cdot\bT)^2}-2\bJ_{\alpha,\beta}\bS-2\lambda_{\beta,\alpha}\bT\ , 
    \\ 
    \frac{\dd\mathcal{L}_{\alpha,\beta}}{\dd\lambda_{\alpha,\beta}} &=\bS^2-1\ , \quad 
     \frac{\dd\mathcal{L}_{\alpha,\beta}}{\dd\lambda_{\beta,\alpha}} =-(\bT^2-1)\  , 
\end{align}\ese
in which we have abbreviated $\bS_\beta=\pl_\beta\bS$, etc., and where $\bJ_{\alpha,\beta}={\rm diag}(w_1(\alpha-\beta),w_2(\alpha-\beta),w_3(\alpha-\beta))$,  and use has been 
made of the relation 
\begin{align*} 
\left((\bS\times\bS_\beta)\times\mbe\right)\times\mbe &= 
\left((\bS\times\bS_\beta)\cdot\mbe\right)\mbe-\bS\times\bS_\beta \\ 
&= (\bS\cdot\mbe)\bS_\beta\times\mbe-(\bS_\beta\cdot\mbe) \bS\times\mbe\  , 
\end{align*} 
and a similar relation for $\bT$. 

However, we can view \eqref{eq:STLagr} as a 
component of a \textit{Lagrangian multiform} by considering the Lagrangian $2$-form 
\be\label{eq:LL2form} 
\mathsf{L}=\mathcal{L}_{\alpha,\beta}(\bS,\bT)\,{\rm d}X_\alpha\wedge{\rm d}X_\beta 
+ \mathcal{L}_{\beta,\gm}(\bT,\bU)\,{\rm d}X_\beta\wedge{\rm d}X_\gm
+ \mathcal{L}_{\gm,\alpha}(\bU,\bS)\,{\rm d}X_\gm\wedge{\rm d}X_\alpha\,,
\ee
in the space of Miwa variables. The assertion that the $2$-form \eqref{eq:LL2form} is a
Lagrangian multiform in the sense of \cite{LobbNij}, is proven by the fact that it 
obeys the \textit{double-zero property} \cite{SleighNijCaud}, namely computing the exterior derivative off-shell, {\it i.e.}, without imposing the generating PDEs as solutions of the EL equation:
\be
{\rm d}\mathsf{L} = (\Box\mathcal{L})_{\alpha,\beta,\gm}{\rm d}X_\alpha\wedge{\rm d}X_\beta\wedge{\rm d}X_\gm \,,\quad (\Box\mathcal{L})_{\alpha,\beta,\gm}:=\pl_\alpha\mathcal{L}_{\beta,\gm}
+\pl_\beta\mathcal{L}_{\gm,\alpha}+\pl_\gm\mathcal{L}_{\alpha,\beta}\,.\ee
Here and below, ${\rm cycl.}$ denotes the two additional terms
obtained by simultaneous cyclic permutation of
$(\alpha,\bS)$, $(\beta,\bT)$ and $(\gm,\bU)$. 
A direct calculation gives
\begin{align}
(\Box\mathcal{L})_{\alpha,\beta,\gm}
={}&\Biggl[
\frac{2(\bS_\gm\times\bS_\beta)\cdot\mbe}
{1+\bS\cdot\mbe}
-\frac{\left((\bS\times\bS_\beta)\cdot\mbe\right)
(\bS_\gm\cdot\mbe)}
{(1+\bS\cdot\mbe)^2}
\nonumber\\
&\qquad
+\frac{\left((\bS\times\bS_\gm)\cdot\mbe\right)
(\bS_\beta\cdot\mbe)}
{(1+\bS\cdot\mbe)^2}
-2\bS_\gm\cdot(\bJ_{\alpha,\beta}\bT)
-2\bS\cdot(\bJ_{\alpha,\beta}\bT_\gm)
\Biggr]+{\rm cycl.}
\nonumber\\
={}&
\frac{[\bS+(2+\bS\cdot\mbe)\mbe]\cdot
(\bS_\gm\times\bS_\beta)}
{(1+\bS\cdot\mbe)^2}
+{\rm cycl.}
\nonumber\\
&+\left(\bS_\gm-2\bS\times(\bJ_{\alpha,\gm}\bU)\right)
\cdot
\left(
\frac{(2+\mbe\cdot\bS)\bS_\beta\times\mbe
-\bS\times\bS_\beta}
{(1+\mbe\cdot\bS)^2}
-2\bJ_{\alpha,\beta}\bT
+2\lambda_{\alpha,\beta}\bS
\right)
+{\rm cycl.}
\nonumber\\
&+\left(\bT_\gm-2\bT\times(\bJ_{\beta,\gm}\bU)\right)
\cdot
\left(
\frac{\bT\times\bT_\alpha
-(2+\mbe\cdot\bT)\bT_\alpha\times\mbe}
{(1+\mbe\cdot\bT)^2}
-2\bJ_{\alpha,\beta}\bS
-2\lambda_{\beta,\alpha}\bT
\right)
+{\rm cycl.}
\nonumber\\
&+8\bS\cdot
\left((\bJ_{\alpha,\beta}\bT)
\times(\bJ_{\alpha,\gm}\bU)\right)
+{\rm cycl.}
\nonumber\\
&+2\left(\bS\times(\bJ_{\alpha,\gm}\bU)\right)\cdot
\left(
\frac{(2+\mbe\cdot\bS)\bS_\beta\times\mbe
-\bS\times\bS_\beta}
{(1+\mbe\cdot\bS)^2}
\right)
+{\rm cycl.}
\nonumber\\
&+2\left(\bT\times(\bJ_{\beta,\gm}\bU)\right)\cdot
\left(
\frac{\bT\times\bT_\alpha
-(2+\mbe\cdot\bT)\bT_\alpha\times\mbe}
{(1+\mbe\cdot\bT)^2}
\right)
+{\rm cycl.}\,.
\label{eq:bigexpr}
\end{align}
In obtaining the second equality, we have used the identity
\begin{align}
\left[\left((\bS\times\bS_\beta)\times\mbe\right)
\times\mbe\right]\cdot\bS_\gm
=&
\left((\bS\times\bS_\beta)\cdot\mbe\right)
(\mbe\cdot\bS_\gm)
-(\bS\times\bS_\beta)\cdot\bS_\gm
\nonumber\\
=&
(\bS\cdot\mbe)(\bS_\beta\times\mbe)\cdot\bS_\gm
-(\bS_\beta\cdot\mbe)(\bS\times\mbe)\cdot\bS_\gm\,. 
\label{eq:SSrel}
\end{align}
The cubic interaction terms cancel by the identity
\begin{align}
&\bT\cdot
\left[
(\bw(\alpha-\beta)\bS)
\times(\bw(\beta-\gm)\bU)
\right]
+\bU\cdot
\left[
(\bw(\beta-\gm)\bT)
\times(\bw(\gm-\alpha)\bS)
\right]
\nonumber\\
&\qquad
+\bS\cdot
\left[
(\bw(\gm-\alpha)\bU)
\times(\bw(\alpha-\beta)\bT)
\right]
=0,
\label{eq:YB}
\end{align}
which follows from \eqref{eq:wwrel}.
The remaining terms in
\eqref{eq:bigexpr}, apart from the products containing
EL expressions, correspond precisely to 
$-(\Box\mathcal{L})_{\alpha,\beta,\gm}$. Therefore, we find the following result 
\begin{align}\label{eq:doublezero} 
& (\Box\mathcal{L})_{\alpha,\beta,\gm} = \nonumber \\ 
& \left[\tfrac{1}{2} \left(\bS_\gm-2\bS\times(\bJ_{\alpha,\gm}\bU) \right)\cdot
\left(\frac{(2+\mbe\cdot\bS)\bS_\beta\times\mbe-\bS\times\bS_\beta}{(1+\mbe\cdot\bS)^2}-2\bJ_{\alpha,\beta}\bT+2\lambda_{\alpha,\beta}\bS\right)\right.  \nonumber \\ 
+& \left. \tfrac{1}{2} \left(\bT_\gamma-2\bT\times(\bJ_{\beta,\gamma}\bU) \right)\cdot
\left(\frac{\bT\times\bT_\alpha-(2+\mbe\cdot\bT)\bT_\alpha\times\mbe}{(1+\mbe\cdot\bT)^2}-2\bJ_{\alpha,\beta}\bS-2\lambda_{\beta,\alpha}\bT\right) \right]\nonumber \\
+& ~ {\rm cycl.}\,, \end{align} 
which is the double-zero expansion for the exterior derivative ${\rm d}\mathsf{L}$ of the 
Lagrangian $2$-form $\mathsf{L}$. This means that ${\rm d}\mathsf{L}$ is a sum of terms 
each of which is a product of two factors vanishing each on the solutions of the 
EL equations. 
Thus, from the multiform EL equations $\delta{\rm d}\mathsf{L}=0$ we recover all the 
equations in the generating system \eqref{eq:LLhiersyst} of the LL hierarchy from this Lagrangian $2$-form. 

\begin{rmk}
     Like the LL Lagrangian \eqref{eq:LLLagr} can be 
expressed in stereographic variables $u,v$, the Lagrangian \eqref{eq:STLagr} can likewise 
be expressed in such variables using the representation \eqref{eq:Sspinrep} for 
$\bS$, and a similar one for $\bT$, namely 
\[ \bT(w,z)=\frac{1}{z-w}\left(wz-1,-i(wz+1),w+z \right) \] 
and use a similar identity as \eqref{eq:Lagrid} to write a Lagrangian in four variables modulo null Lagrangian terms
\be
\mathcal{L}_{\alpha,\beta}(u,v,w,z) = i\frac{\pl_\beta(u+v)}{v-u}-i\frac{\pl_\alpha(w+z)}{z-w} -2 \frac{{\cal H}_{\alpha,\beta}(u,v,w,z)}{(v-u)(z-w)}\,,
\ee 
with the quantity ${\cal H}_{\alpha,\beta}(u,v,w,z)$ in the form
\[  w_1(\alpha-\beta)\,(uv-1)(zw-1)-
w_2(\alpha-\beta)\,(uv+1)(wz+1)+w_3(\alpha-\beta)\,(u+v)(w+z) \,.\]
Here, we must remember that the variables $u,v$ and $w,z$ are related to the $\alpha$- 
and $\beta$-directions respectively.
The EL equations yield four coupled first order differential 
equations, which could lead to a system of PDEs for 
$u,v$ (by eliminating $w,z$) corresponding precisely to the generating system for $\bS$, cf. \eqref{eq:genRQS}, with the $(u,v)$-parameterisation in terms of \eqref{eq:Sspinrep}. We omit the explicit expressions here.  
\end{rmk}

\begin{rmk}
 There is an elliptic chiral field Lagrangian density presented in 
\cite{Cher81}, 
\[ \mathcal{L}={\rm tr}\left( g_\alpha g^{-1}\bJ g_\beta g^{-1}\right)\ , \quad {\rm where}\quad 
g_\alpha=\pl_\alpha g\ ,~ g_\beta=\pl_\beta g\  ,  \] 
(in our notation) for some $3\times 3$ matrix $g$, with EL equations 
\[ \frac{\delta\mathcal{L}}{\delta g^T}=-g^{-1}\left[ \bJ g_{\alpha\beta}g^{-1}+g_{\alpha\beta}g^{-1}\bJ
-g_\alpha g^{-1}g_\beta g^{-1}\bJ-g_\beta g^{-1}g_\alpha g^{-1}\bJ \right]=0\  . \] 
According to \cite{Cher81} the matrix $g$ should be related to the spin vectors $\bS$, $\bT$ via a 
${\rm SO}(3)$  realisation of the spin algebra, that this representation connects 
the above EL equation to the system \eqref{eq:LLhiersysta}, but sufficient details were not provided. 
\end{rmk}


\section{The KN Lagrangian multiform} 
\label{sec:4}

Inspired by the result of the previous section, in treating the KN hierarchy we will now not take the Lax representation as a starting point, but the Lagrangian 
structure, the reason being that in the spin-zero case, {\it  i.e.}, $\bS^2=0$, the Lagrangian actually 
provides information that is not directly present in the Lax representation, as we shall see below. 

Let $\mbe$ be a fixed unit vector, and denote $\pl_\beta\bS, \pl_\alpha\bT$ respectively by $\bS_\beta, \bT_\alpha$.    Considering the Lagrangian for the spin-zero case, we can write:  
\be\label{eq:KNgenLagr} 
\mathcal{L}_{\alpha,\beta} =\frac{\mbe\cdot(\bS\times\bS_\beta)}{\mbe\cdot\bS}
-\frac{\mbe\cdot(\bT\times\bT_\alpha)}{\mbe\cdot\bT} +c\,\bS\cdot\bw(\alpha-\beta)\bT+\lambda_{\alpha,\beta}\bS^2-\lambda_{\beta,\alpha}\bT^2\, , 
\ee
where $c$ is a constant to be determined later, and where $\lambda_{\alpha,\beta}$ and 
$\lambda_{\beta,\alpha}$ are Lagrange multipliers, associated with the 
constraints $\bS^2=\bT^2=0$. The EL equations are 
\begin{subequations}\label{eq:KNEL} \begin{align} 
\frac{\dd\mathcal{L}_{\alpha,\beta}}{\dd\bS} &= \frac{\bS_\beta\times\mbe}{\mbe\cdot\bS}-\frac{\bS\times\bS_\beta}{(\mbe\cdot\bS)^2}+c\,\bw(\alpha-\beta)\bT+2\lambda_{\alpha,\beta}\bS=0\ , \label{eq:KNELa} \\
\frac{\dd\mathcal{L}_{\alpha,\beta}}{\dd\bT} &= -\frac{\bT_\alpha\times\mbe}{\mbe\cdot\bT}+\frac{\bT\times\bT_\alpha}{(\mbe\cdot\bT)^2}+c\,\bw(\alpha-\beta)\bS-2\lambda_{\beta,\alpha}\bT=0\ . \label{eq:KNELb}
\end{align} \end{subequations} 
By taking cross products, we get
\begin{equation}\label{eq:KNhiersyst}  
\bS\times\frac{\dd\mathcal{L}_{\alpha,\beta}}{\dd\bS}=\bS_\beta-\bS\times\bJ_{\alpha,\beta}\bT=0\ ,
\quad \bT\times\frac{\dd\mathcal{L}_{\alpha,\beta}}{\dd\bT}=-\bT_\alpha
-\bT\times\bJ_{\alpha,\beta}\bS=0\ ,
\end{equation} 
setting $-c\,\bw(\alpha-\beta)=:\bJ_{\alpha,\beta}$. 
The system \eqref{eq:KNhiersyst} is essentially the same system
\eqref{eq:LLhiersyst} as for the LL equation, except for the normalisation of the spins. However,
the latter implies that unlike in the LL case, we cannot solve the spin $\bT$ in terms of the spin $\bS$
from \eqref{eq:KNhiersyst} (or vice versa).
 But the EL equations in their `raw form' \eqref{eq:KNEL}
do provide us here with an expression for $\bT$ in terms of $\bS$, and vice versa, with the help of the
fixed vector $\mbe$, namely
\begin{equation} \label{eq:TT}
\bT=\bJ_{\alpha,\beta}^{-1}\left[\frac{\bS_\beta\times\mbe}{\mbe\cdot\bS}-\frac{\bS\times\bS_\beta}{(\mbe\cdot\bS)^2}+2\lambda_{\alpha,\beta}\bS \right]\ ,
\end{equation}
which can be compared with \eqref{eq:JT}. Inserting \eqref{eq:TT} into the second part of
\eqref{eq:KNhiersyst} we get a PDE in terms of $\bS$: 
\[
\pl_\alpha\left(\frac{\bS_\beta\times\mbe}{\mbe\cdot\bS}-\frac{\bS\times\bS_\beta}{(\mbe\cdot\bS)^2}+2\lambda_{\alpha,\beta}\bS  \right) =\frac{\bJ^2}{J_1J_2J_3}\left[\left( \frac{\bS\times\bS_\beta}{(\mbe\cdot\bS)^2}-\frac{\bS_\beta\times\mbe}{\mbe\cdot\bS}-2\lambda_{\alpha,\beta}\bS \right)\times\bJ^2\bS \right]\ ,
\]
in which we have suppressed the indices of the matrix $\bJ_{\alpha,\beta}=:\bJ$ (constant with respect to derivatives in Miwa variables), and used
$\bJ\left(\bT\times\bJ\bS\right)=(J_1J_2J_3)^{-1}\bJ^2\left[(\bJ\bT)\times\bJ^2\bS\right]$.
On the other hand from \eqref{eq:KNhiersyst}, taking another cross product, we get
\[ \bS\times\bS_\beta=(\bS\cdot\bJ_{\alpha,\beta}\bT)\bS \implies
(\bS_\beta^2)\bS=(\bS\cdot\bJ_{\alpha,\beta}\bT)\bS_\beta\times\bS=-(\bS\cdot\bJ_{\alpha,\beta}\bT)^2\bS\  , \] 
and hence
\begin{equation}\label{eq:SSTT} 
(\bS\cdot\bJ_{\alpha,\beta}\bT)^2=-\bS_\beta^2=-\bT_\alpha^2\  . 
\end{equation}

Extending the KN system with a third direction labelled by a parameter $\gamma$, much
like in the LL case of Section~\ref{sec:3}, we consider additional Lagrangian components
$\mathcal{L}_{\beta,\gm}(\bT,\bU)$ and $\mathcal{L}_{\gm,\alpha}(\bU,\bS)$
as before, with the same fixed vector $\mbe$ and the same constant $c$,
\bse \begin{align}\label{eq:KNgenLagrb}
&\mathcal{L}_{\beta,\gm} =\frac{\mbe\cdot(\bT\times\bT_\gm)}{\mbe\cdot\bT}
-\frac{\mbe\cdot(\bU\times\bU_\beta)}{\mbe\cdot\bU} +c\,\bT\cdot\bw(\beta-\gm)\bU+\lambda_{\beta,\gm}\bT^2-\lambda_{\gm,\beta}\bU^2\ ,  \\
&\mathcal{L}_{\gm,\alpha} =\frac{\mbe\cdot(\bU\times\bU_\alpha)}{\mbe\cdot\bU}
-\frac{\mbe\cdot(\bS\times\bS_\gm)}{\mbe\cdot\bS} +c\,\bU\cdot\bw(\gm-\alpha)\bS+\lambda_{\gm,\alpha}\bU^2-\lambda_{\alpha,\gm}\bS^2\ . \label{eq:KNgenLagrc}
\end{align}\ese

The KN Lagrangian $2$-form structure is given by a similar formula as \eqref{eq:LL2form} 
with Lagrangian components of the form \eqref{eq:KNgenLagr}, \eqref{eq:KNgenLagrb} and \eqref{eq:KNgenLagrc}. The exterior derivative again possesses a double-zero 
structure, namely, 
after a similar off-shell calculation as in section 3 (using once again \eqref{eq:SSrel}): 
\begin{align}
 (\Box\mathcal{L})_{\alpha,\beta,\gm}& = 
 \frac{(\bS_\gm\times\bS_\beta)\cdot\mbe}{\bS\cdot\mbe}
+\frac{(\bS_\gamma\times\bS_\beta)\cdot\bS}{(\bS\cdot\mbe)^2} 
-\bS_\gm\cdot(\bJ_{\alpha,\beta}\bT)-\bS\cdot(\bJ_{\alpha,\beta}\bT_\gm) + {\rm cycl. } \nonumber \\ 
&=\left(\bS_\gm-\bS\times(\bJ_{\alpha,\gm}\bU) \right)\cdot
\left(\frac{(\mbe\cdot\bS)\bS_\beta\times\mbe-\bS\times\bS_\beta}{(\mbe\cdot\bS)^2}-\bJ_{\alpha,\beta}\bT+2\lambda_{\alpha,\beta}\bS\right)+{\rm cycl.}   \nonumber \\ 
&\quad  +\left(\bT_\gamma-\bT\times(\bJ_{\beta,\gamma}\bU) \right)\cdot
\left(\frac{\bT\times\bT_\alpha-(\mbe\cdot\bT)\bT_\alpha\times\mbe}{(\mbe\cdot\bT)^2}-\bJ_{\alpha,\beta}\bS-2\lambda_{\beta,\alpha}\bT\right) +{\rm cycl.} \nonumber \\ 
 &\quad -\left(\bS\times\bJ_{\alpha,\gamma}\bU\right)\cdot(\bJ_{\alpha,\beta}\bT)
 -(\bJ_{\alpha,\beta}\bS)\cdot\left(\bT\times\bJ_{\beta,\gamma}\bU\right) +{\rm cycl.} \nonumber \\ 
&\quad - (\Box\mathcal{L})_{\alpha,\beta,\gamma}\  , 
\end{align}
where the last term arises from correction terms stemming from the earlier factorised form, and the cubic terms  vanish by the identity \eqref{eq:YB}.  Thus, we get the double-zero form: 
\begin{align} 
(\Box\mathcal{L})_{\alpha,\beta,\gamma}  =& 
\left[\tfrac{1}{2}\left(\bS_\gm-\bS\times(\bJ_{\alpha,\gm}\bU) \right)\cdot
\left(\frac{(\mbe\cdot\bS)\bS_\beta\times\mbe-\bS\times\bS_\beta}{(\mbe\cdot\bS)^2}-\bJ_{\alpha,\beta}\bT+2\lambda_{\alpha,\beta}\bS\right)\right.   \nonumber \\ 
+&  \left.\tfrac{1}{2}\left(\bT_\gamma-\bT\times(\bJ_{\beta,\gamma}\bU) \right)\cdot
\left(\frac{\bT\times\bT_\alpha-(\mbe\cdot\bT)\bT_\alpha\times\mbe}{(\mbe\cdot\bT)^2}-\bJ_{\alpha,\beta}\bS-2\lambda_{\beta,\alpha}\bT\right)\right] \nonumber\\
 +& ~{\rm cycl.} \ , 
\end{align} 
where each of the terms is a product of an EL form \eqref{eq:KNEL} and a consequence of the
EL forms \eqref{eq:KNhiersyst}.
This proves that the KN Lagrangian $2$-form $\mathsf{L}$, 
with coefficients given by \eqref{eq:KNgenLagr} yields the MDC system of equations given by the EL forms via the multiform variational relations $\delta{\rm d}\mathsf{L}=0$. 

It remains to ascertain that the Lagrangian structure thus proposed coincides, in fact, with the
one belonging to the KN hierarchy. For this it suffices to make sure that in the lowest
terms of an expansion of the Miwa variables we recover the Lagrangian for the KN equation. This is explained in Remark \ref{rmk:KNlax} below. 

\begin{rmk} 
The Lagrange multipliers $\lambda_{\alpha,\beta}$ and
$\lambda_{\beta,\alpha}$ can be solved from \eqref{eq:KNEL} by squaring these expressions,
using $\bS^2=\bT^2=0$ (so that the multipliers enter linearly), leading to
\bse\label{eq:Lagrmultipls}\begin{align}
\lambda_{\alpha,\beta}&=\tfrac{1}{4} \frac{(\mbe\cdot\bS_\beta)^2-3\bS_\beta^2+(\mbe\cdot\bS)^2(\bJ_{\alpha,\beta}\bT)^2}{(\mbe\cdot\bS)
(\mbe\cdot(\bS\times\bS_\beta))}\  , \label{eq:Lagrmultiplsa} \\
\lambda_{\beta,\alpha}&=\tfrac{1}{4} \frac{(\mbe\cdot\bT_\alpha)^2-3\bT_\alpha^2+(\mbe\cdot\bT)^2(\bJ_{\alpha,\beta}\bS)^2}{(\mbe\cdot\bT)
(\mbe\cdot(\bT\times\bT_\alpha))}\  .   \label{eq:Lagrmultiplsb}
\end{align}\ese
Without loss of generality, we can parametrise $\bS$ and $\bT$ as follows
\[ \bS=\frac{\sqrt{\bS_\alpha^2}}{2u_\alpha}\left(u^2-1, -i(u^2+1),2u \right)\ , \quad
\bT=\frac{\sqrt{\bT_\beta^2}}{2v_\beta}\left(v^2-1,-i(v^2+1),2v \right)\ , \]
in accordance with \eqref{eq:S0}. The latter yields
\[ (\bS_{\alpha\alpha})^2=2\bS_\alpha^2\left[ \left(\frac{u_{\alpha\alpha\alpha}}{u_\alpha}-\tfrac{3}{2}\frac{u_{\alpha\alpha}^2}{u_\alpha^2}\right)-\tfrac{1}{2}\left(\frac{(\bS_\alpha^2)_{\alpha\alpha}}{\bS_\alpha^2}-\tfrac{3}{2}\frac{(\bS_\alpha^2)_\alpha^2}{(\bS_\alpha^2)^2} \right)  \right]\ ,   \]
and similarly for $(\bT_{\beta\beta})^2$.

\end{rmk}

\begin{rmk}\label{rmk:KNlax}
On the level of the Lax pair, the system \eqref{eq:KNhiersyst}
can be obtained from a Lax pair analogous to \eqref{eq:LLLax}, namely
\begin{equation}\label{eq:KNgenLax}
\pl_\alpha\vf =\tfrac{1}{2}(\bw(\kp-\alpha)\bS)\cdot\boldsymbol{\sigma}\,\vf\ , \quad
\pl_\beta\vf =\tfrac{1}{2}(\bw(\kp-\beta)\bT)\cdot\boldsymbol{\sigma}\,\vf\ ,
\end{equation}
where now, apart from having removed the factor $i$, the spins $\bS$ and $\bT$ have length zero, $\bS^2=\bT^2=0$. The compatibility of \eqref{eq:KNgenLax} gives
\[ \bS_\beta=-i\,\bS\times (\bw(\alpha-\beta)\bT)\ , \quad \bT_\alpha=-i\,\bT\times (\bw(\beta-\alpha)\bS)\  , \]
which coincides with the system coming from \eqref{eq:KNEL} if we set $c=i$, which means
$\bJ_{\alpha,\beta}=-i\bw(\alpha-\beta)$. The factor $\tfrac12$ in \eqref{eq:KNgenLax} is a normalisation of the Miwa variables: \eqref{eq:KNgenLax} reduces to \eqref{eq:KNLax} under $X_\alpha=2x$.

Let us now expand the second part of \eqref{eq:KNgenLax} in powers of $\delta=\alpha-\beta$,
using the approximations
\[ w_i(\delta)\approx\frac{1}{\delta}-\tfrac{1}{2}e_i\delta+\mathcal{O}(\delta^3)\ , \]
and
\begin{align*}
w_i(\kp+\delta)&\approx  w_i(\kp)\left[1+\tfrac{1}{2}\delta\,\frac{\wp'(\kp)}{\wp(\kp)-e_i}
+\tfrac{1}{2}\delta^2\left(2\wp(\kp)+e_i \right)+\cdots  \right] \\
&= w_i(\kp)-\delta\,v_i(\kp)
+\delta^2\left(w_i^3(\kp)+\tfrac{3}{2}e_iw_i(\kp)\right)+\cdots   \ , \qquad i,j,k=1,2,3~{\rm cycl.}\ ,
\end{align*}
where $v_i(\kp):=w_j(\kp)w_k(\kp)$. Writing $\pl_\beta=\pl_\alpha+\delta\,\pl_\alpha'+\cdots$, the
first two orders of the second linear problem give
\[ \pl_\alpha\vf=\tfrac{1}{2}\left(\bw(\kp-\alpha)\bS\right)\cdot\boldsymbol{\sigma}\,\vf\ ,\quad
\pl_\alpha'\vf =\tfrac{1}{2} \left[\bw(\kp-\alpha)\bS_1-\bv(\kp-\alpha)\bS\right]\cdot\boldsymbol{\sigma}\,\vf\ , \]
which is of the form of the KN Lax pair \eqref{eq:KNLax}, with the coefficient $\bS_1$ of the
expansion of $\bT$ to be determined (see 
derivation  ins Section \ref{sec:22} leading to the expression \eqref{eq:KNT}).  
However, at the same time we have the expression 
\eqref{eq:TT}, so we need the expansion for the Lagrange multiplier
\[ \lambda_{\alpha,\alpha-\delta}\approx -\frac{1}{2\delta}\frac{(\mbe\cdot\bS)(\bS\cdot\bS_1)}{\mbe\cdot(\bS\times\bS_\alpha)}+\mathcal{O}(1)\ ,  \] 
as a consequence of \eqref{eq:Lagrmultiplsa}, from which we can infer that in leading order 
\[ \frac{i}{\delta}\bS-\frac{1}{\delta}\frac{(\mbe\cdot\bS)(\bS\cdot\bS_1)}{\mbe\cdot(\bS\times\bS_\alpha)}\bS=0 \implies \bS_1=i\frac{\bS_\alpha\times\mbe}{\mbe\cdot\bS}+ q\bS\  , \] 
where $q$ is a factor that can be determined by the compatibility relations. This is compatible with \eqref{eq:KNT} (we omit the details). 
\end{rmk}
\section{Concluding Remarks} 
\label{sec:5}

In this paper we have established the Lagrangian multiform structure of both the LL  and the 
KN hierarchy, in terms of Miwa variables, where the latter arises as the spin-zero branch of a common two-spin structure. The main 
tool for demonstrating that the Lagrangians \eqref{eq:LLLagr} and \eqref{eq:KNLagr} respectively 
are the components of a Lagrangian $2$-form \cite{LobbNij,SleighNijCaud} is the double-zero structure which encodes 
the EL equations for the en hierarchies. The multiform structure allows one to investigate the 
symmetries of the hierarchies, in the sense of \cite{Petrera-Vermeeren,SleighNijCaud}, or to form a path to quantisation via a Feynman path integral. Note also the hidden presence of the classical  $r$-matrix 
\be 
r(\kp-\lambda)=\sum_{j=1}^3 w_j(\kp-\lambda) \sigma_j\otimes\sigma_j \,,\ee 
(which obeys the classical Yang--Baxter relation as a consequence of \eqref{eq:wwrel}) 
in the Lagrangian via the term 
\be \bS\cdot\bw(\alpha-\beta)\bT= \tfrac{1}{4}({\rm tr}\otimes{\rm tr}) \left( r(\alpha-\beta)(\bS\cdot\boldsymbol{\sigma}\otimes \bT\cdot\boldsymbol{\sigma})\right)\  . \ee
In fact, in the computation of the double-zero structure of $\Box\mathcal{L}$ in section \ref{sec:32} (and likewise in section \ref{sec:4}), it is essentially 
the classical Yang--Baxter equation for this $r$-matrix that accounts for the cancellation of the ``unwanted terms" 
\eqref{eq:YB} that occur through a double cross product. The appearance of a classical $r$-matrix in 
Lagrangian $2$-form structures was also noted in \cite{CSV2024}. 

A next step in this development of multiforms for elliptic models would be to extend the results of the present study to the (multiform) 
Lagrangian structures of the semi-discrete and fully discrete LL systems, which were found in 
\cite{Skly1982} and \cite{NijPap} respectively. In the case of the KN hierarchy the fully discrete 
case is given by the Q4 equation of \cite{ABS, Adler2, Nij} for which a conventional Lagrangian structure was 
given in \cite{ABS} and the multiform structure in \cite{BS2010,verm, xennijlobb}. One of the aims of the 
multiform theory is to develop an effective quantisation theory, through a Feynman path integral 
mechanism, a first step of which was done in \cite{KingNij}. In the context of spin models such as the 
ones discussed here, the classic results of \cite{JevPap1979,Klauder} could form helpful ingredients.

\section*{Acknowledgements} FN is grateful for the hospitality of the 
Mathematics Department of Shanghai University while this work was done. CZ was supported by NSFC (No. 12171306). DJZ was supported by NSFC (Nos. 12671301, 12271334 and 12411540016). 

\appendices
\section{Spin representation of $\rm{PGL}(2)$ invariants} \label{app:1}

Introducing a ``spin matrix'' in the following way:    
\be\label{eq:spinmat}   
\mathsf{S}:=\boldsymbol{G}\,\boldsymbol{\sigma}_3\,\boldsymbol{G}^{-1}=\boldsymbol{S}(u,v)\cdot\boldsymbol{\sigma}\ , \quad
\boldsymbol{G}=\left(\begin{array}{cc} 1&1\\ u&v\end{array}\right)\  , 
\ee 
using the standard Pauli matrices $\boldsymbol{\sigma}=(\sg_1,\sg_2,\sg_3)$, we can identify a unit spin vector as 
\be\label{eq:spinvect}
\boldsymbol{S}(u,v)=\frac{1}{v-u}\left( uv-1,-i(uv+1),u+v\right)\  , \quad |\boldsymbol{S}|^2=
\boldsymbol{S}\cdot\boldsymbol{S}=1\  , 
\ee
where $u,v\in {\bf P}^1$, $u\neq v$. Geometrically  the unit (complex) sphere is parametrised by two independent projective coordinates $u, v$. The real sphere
appears when imposing $v = -1/\bar{u}$. 
The columns of $\boldsymbol{G}$ are representatives of the $1$ and $-1$
eigenlines of $\mathsf{S}$. Right multiplication by an invertible diagonal matrix rescales the eigenvectors and
leaves $\mathsf{S}$ unchanged.

\subsection{Properties of the spin representation} \label{app:SS}

The following key properties of \eqref{eq:spinvect} can be found, for instance,  in \cite{Adler2000} 
\bse\label{eq:spinrels}\begin{align} 
& \bS(v,u)=-\bS(u,v)\ , \label{eq:spinrelsa}\\ 
& 1+\bS(u,v)\cdot\bS(w,z)=2\frac{(v-w)(z-u)}{(v-u)(z-w)}\ , \label{eq:spinrelsb}\\ 
& i\bS(u,v)\times\bS(w,z)+\tfrac{1}{2}\left(1+\bS(u,v)\cdot\bS(w,z)\right)\,\left(\bS(w,v)+\bS(z,u) \right)=0\ , \label{eq:spinrelsc} \\ 
&  \bS(u,v)+\bS(w,z)-\tfrac{1}{2}(1+\bS(u,v)\cdot\bS(w,z))(\bS(w,v)+\bS(u,z)) = 0\ ,
\label{eq:spinrelsd} 
\end{align}
where notably the r.h.s. of \eqref{eq:spinrelsb} is the well-known anharmonic ratio. 
The relation \eqref{eq:spinrelsc} can also be rewritten as 
\begin{equation}
\frac{i\bS(u,v)\times\bS(w,z)+\bS(u,v)+\bS(w,z)}{1+\bS(u,v)\cdot\bS(w,z)}=\bS(u,z)\  . 
\end{equation}\ese 
The proof of \eqref{eq:spinrels} is through direct computation.

\subsection{ Invariance under $\rm{PGL}(2)$} 
The group $\rm{PGL}(2)$ acts projectively on the matrices $\bG=\bG(u,v)$ by the action 
$\bG\to\bM\bG\bD^{-1}=\wt{\bG}$, where $\bM=\left(\begin{array}{cc} \alpha &\beta\\ \gamma &\delta\end{array}\right)$ is a contant matrix, and $\bD$ is a suitable diagonal matrix s.t. 
the upper row of $\wt{\bG}$ remains only a row of 1s. This induces the fractional linear map 
\[ (u,v) \mapsto \left(\wt{u}=\frac{\gamma+\delta u}{\alpha+\beta u}\,,\, \wt{v}=\frac{\gamma+\delta v}{\alpha+\beta v}\right)\ . \] 
The induced action on the spin vector $\bS(u,v)$, as a consequence of \eqref{eq:spinvect} is 
computed easily:\\
Since $S_j=\tfrac{1}{2}{\rm tr}(\bG\boldsymbol{\sigma}_3\bG^{-1}\boldsymbol{\sigma}_j)$, 
so that 
\begin{align*} 
& \wt{\bS}\cdot\boldsymbol{\sigma}=
\tfrac{1}{2}\sum_{i=1}^3\,{\rm tr}\left(\bM\bG\boldsymbol{\sigma}_3\bG^{-1}\bM^{-1}\boldsymbol{\sigma}_i\right)\boldsymbol{\sigma}_i= \tfrac{1}{2}\sum_{i,j=1}^3 
S_j\,{\rm tr}\left(\bM\boldsymbol{\sigma}_j\bM^{-1}\boldsymbol{\sigma}_i\right)\\ 
& \implies \wt{S}_i= \tfrac{1}{2}\sum_{j=1}^3 {\rm tr}\left(\bM^{-1}\boldsymbol{\sigma}_i\bM\boldsymbol{\sigma}_j \right)\,S_j=\sum_{j=1}^3 \mathcal{M}_{ij} S_j\ , \quad {\rm with}\quad \mathcal{M}_{ij}= \tfrac{1}{2} {\rm tr}\left(\bM^{-1}\boldsymbol{\sigma}_i\bM\boldsymbol{\sigma}_j \right)\ . 
\end{align*}
Thus, we get the action of the $\rm{PGL}(2)$ group on the spin vector in the form 
\be
\wt{\bS}=\mathcal{M}\bS\,,
\ee
with
\begin{equation}\label{eq:spinact} 
\mathcal{M}=\frac{1}{2\Delta}\left(\begin{array}{ccc}  
\alpha^2-\beta^2-\gamma^2+\delta^2 & \frac{1}{i}(\alpha^2+\beta^2-\gamma^2-\delta^2) & 
2(\delta\gamma-\alpha\beta) \\
i(\alpha^2-\beta^2+\gamma^2-\delta^2) & \alpha^2+\beta^2+\gamma^2+\delta^2 & -2i (\alpha\beta+\gamma\delta) \\ 
2(\beta\delta-\alpha\gamma) & 2i(\alpha\gamma+\beta\delta) & 2(\alpha\delta+\beta\gamma) 
\end{array}\right)\ , 
\end{equation}
where $\Delta=\alpha\delta-\beta\gamma$. As we shall show below, $\mathcal{M}$ is an orthogonal matrix, hence it preserves the inner products of $\bS$ and its derivatives, 
which guarantees the M\"obius invariance of their expressions in terms of the projective 
coordinates $u,v$. 

Now, the question arises as to why this constitutes a group. So suppose that we are composing 
two such transformations, {\it i.e.},
$\bS\to\mathcal{N}\bS=\wh{\bS}\to\mathcal{M}\wh{\bS}=\mathcal{M}\mathcal{N}\bS$
(with $\wh{\bS}=\mathcal{N}\bS$ and $\wt{\bS}=\mathcal{M}\bS$), what happens to the combined transformation $\mathcal{M}\mathcal{N}$? The computation:
\begin{align*}
(\mathcal{M}\mathcal{N})_{ij} &= \sum_{k=1}^3 \mathcal{M}_{ik}\mathcal{N}_{kj} = \tfrac{1}{4} 
\sum_{k=1}^3 {\rm tr}(\bM^{-1}\boldsymbol{\sigma}_i\bM\boldsymbol{\sigma}_k)\,{\rm tr}(\bN^{-1}\boldsymbol{\sigma}_k\bN\boldsymbol{\sigma}_j) \\ 
& = \tfrac{1}{4}\sum_{k=1}^3 ({\rm tr}\otimes{\rm tr})\left[(\bM^{-1}\boldsymbol{\sigma}_i\bM\boldsymbol{\sigma}_k)\otimes (\bN^{-1}\boldsymbol{\sigma}_k\bN\boldsymbol{\sigma}_j) \right] \\ 
&= \tfrac{1}{4}\sum_{k=1}^3 ({\rm tr}\otimes{\rm tr})\left[
(\bM^{-1}\boldsymbol{\sigma}_i\bM\otimes\bN\boldsymbol{\sigma}_j\bN^{-1})\, 
\cancelto{2\mathcal{P}-\bun\otimes\bun}{(\boldsymbol{\sigma}_k\otimes\boldsymbol{\sigma}_k)} \right] \\ 
&= \frac{1}{2} {\rm tr} \left( \bM^{-1}\boldsymbol{\sigma}_i\bM\bN\boldsymbol{\sigma}_j\bN^{-1}\right)=\tfrac{1}{2}{\rm tr}\left((\bM\bN)^{-1} \boldsymbol{\sigma}_i(\bM\bN)\boldsymbol{\sigma}_j\right) \ , 
\end{align*}
where in the last step we used the permutation matrix 
\[ \mathcal{P}=\tfrac{1}{2}(\bun\otimes\bun+\sum_{k=1}^3\boldsymbol{\sigma}_k\otimes\boldsymbol{\sigma}_k)\  , \] 
which has the property that $({\rm tr}\otimes{\rm tr})\left(\mathcal{P}(\mathcal{A}\otimes\mathcal{B})\right)={\rm tr}(\mathcal{A}\mathcal{B})$. 
Thus, the $3\times 3$ matrix of the composed group action possesses the expected form in 
terms of the product of $2\times 2$ matrices $\bM$ and $\bN$.  

\begin{rmk}
     From the composition relation we see that if $\bN=\bM^{-1}$ 
     then $(\mathcal{MN})_{ij}=\tfrac{1}{2}{\rm tr}(\boldsymbol{\sigma}_i\boldsymbol{\sigma}_j)=\delta_{ij}$. But in that case
\[\mathcal{N}_{ij}=\tfrac{1}{2}{\rm tr}(\bM\boldsymbol{\sigma}_i\bM^{-1}\boldsymbol{\sigma}_j)
=\tfrac{1}{2}{\rm tr}(\bM^{-1}\boldsymbol{\sigma}_j\bM\boldsymbol{\sigma}_i)=\mathcal{M}_{ji}\,,\]
Thus, 
$\mathcal{M}\mathcal{M}^T=\mathcal{I}$, ($\mathcal{I}$ being the 3$\times$3 unit matrix), 
which means that the matrix $\mathcal{M}$ 
is orthogonal. This can also be checked directly from the explicit form of the 
matrix $\mathcal{M}$ given in \eqref{eq:spinact}. 
\end{rmk}

\subsection{ Infinitesimal forms} 
\label{app:inf}Consider $\bS(u,u')$ with $u'=u(x+\delta)$, {\it i.e.},  a shift along the lattice direction, 
and Taylor expand in $\delta$: 
\[ \bS(u,u')\sim \frac{1}{\delta}\frac{1}{u_x}(u^2-1,-i(u^2+1),2u)+(u,-iu,1)-\frac{u_{xx}}{2u_x^2}(u^2-1,-i(u^2+1),2u)+ \mathcal{O}(\delta)\ . \] 
By setting $\bS \sim \frac{1}{\delta}\bS_0 + \bS_1 + \mathcal{O}(\delta)$,  one has
\begin{align} \label{eq:limprops} 
& \bS_0(u):=\frac{1}{u_x}(u^2-1,-i(u^2+1),2u)\  , \quad \bS_1(u)=\frac{1}{2}(\bS_0)_x\nonumber \\ 
&\implies \bS_0(u)^2=0\ , \quad \bS_0(u)\cdot\bS_1(u)=0\ , \quad \bS_1(u)^2=1\ . 
\end{align}
The zero-spin vector $\bS_0$ has some remarkable properties, In fact, it can be straightforwardly 
verified that 
\begin{align}\label{eq:spinlengths} 
& \bS_0^2=0\ , \quad (\bS_0)_x^2=4\ , \quad (\bS_0)_{xx}^2=8\left(\frac{u_{xxx}}{u_x}-\frac{3}{2}
\frac{u_{xx}^2}{u_x^2}\right)=:8S(u)\ ,  \\  
& (\bS_0)_{xxx}^2=16 S(u)^2\ , \quad    (\bS_0)_{xxxx}^2=36(S(u))_x^2-16 S(u)(S(u))_{xx}+32S(u)^3\ , \nonumber 
\end{align}
where $S(u)$ denotes the Schwarzian derivative, and thus the lengths of the derivatives of $\bS_0$, all are expressible in the two basic differential invariants: the constant and the Schwarzian derivative. 

\subsection{ Spin parametrisation from the Lax forms}

Let us start from the following equations for spin vectors $\bS$ and $\bT$:
\be\label{eq:STsyst} 
\bS_x=2i\bS\times\bT\ , \quad {\rm with}\quad \bS^2=0\ , \quad \bS\cdot\bT=1\  . 
\ee
As a consequence we have 
\[ \bS\times\bS_x=2i\bS  \quad \Rightarrow\quad 2i\bS\times\bS_x=-(\bS_x^2)\bS\  . \] 
Thus, we have $\bS_x^2=4$, in accordance with \eqref{eq:spinlengths}. This implies 
that this spin w.l.o.g. can be parametrised as $\bS_0$ in \eqref{eq:limprops}. 

\begin{lemma}
The spin vector $\bS$ solving eqs. \eqref{eq:STsyst} can, locally be uniquely, parametrised in the form \eqref{eq:limprops}. This parametrisation is equivariant under a
 $\mathrm{PGL}(2)$-action on $u$. 
\end{lemma}
\begin{proof} Let $\bS=(a,ib,c)$, subject to $\bS^2=0$, $\bS_x^2=4$. It follows 
that 
\[ c^2=b^2-a^2~\Rightarrow~cc_x=bb_x-aa_x\ , ~{\rm while}~ c_x^2=4+b_x^2-a_x^2\ . \] 
Thus, 
\[ c^2c_x^2=b^2b_x^2+a^2a_x^2-2aba_xb_x=(b^2-a^2)(b_x^2-a_x^2+4)\ , \] 
from which we have the relation 
\[ (ab_x-ba_x)^2=4(b^2-a^2)\ .  \] 
Now define 
\[   v:=\frac{c}{a+b}\implies v^2=\frac{b-a}{b+a}\implies v^2+1=\frac{2b}{a+b}~{\rm and}~1-v^2=\frac{2a}{a+b}\ . \] 
Hence, 
\[ \bS=\frac{a+b}{2}\left(1-v^2,i(1+v^2),2v\right)\  , \] 
while
\[ 2vv_x=\frac{2(ab_x-ba_x)}{(b+a)^2}\implies v_x=\frac{ab_x-ba_x}{(a+b)c}\implies 
  v_x^2=\frac{4(b^2-a^2)}{(a+b)^2(b^2-a^2)}\  ,   \]
and thus $ \frac{a+b}{2}=\pm\frac{1}{v_x}$, 
leading up to a free sign choice to \eqref{eq:limprops}. Thus, we conclude that 
the system \eqref{eq:STsyst} is equivalent to the spin-zero parametrisation. The ${\rm PGL}(2)$-invariance of the parametrisation can also be easily checked. 
\end{proof}

\medskip

\noindent Frank Nijhoff

\noindent {\rm School of Mathematics, University of Leeds, Leeds LS2 9JT, United Kingdom}

\noindent  \url{f.w.nijhoff@leeds.ac.uk}

~~~~~

\noindent Cheng Zhang

\noindent {\rm Department of Mathematics, Shanghai University, Shanghai 200444, China}

\noindent {\rm Newtouch Center for Mathematics of Shanghai University, Shanghai 200444, China}

\noindent \url{ch.zhang.maths@gmail.com}

~~~~~

\noindent Da-jun Zhang

\noindent {\rm Department of Mathematics, Shanghai University, Shanghai 200444, China}

\noindent {\rm Newtouch Center for Mathematics of Shanghai University, Shanghai 200444, China}

\noindent \url{djzhang@staff.shu.edu.cn}

\end{document}